\documentclass[letterpaper]{article} 
\usepackage{aaai2027}  
\usepackage[hyphens]{url}  
\usepackage{graphicx} 
\usepackage{natbib}  
\usepackage{caption} 
\usepackage{algorithm}
\usepackage{algorithmic}

\usepackage{newfloat}
\usepackage{listings}
\DeclareCaptionStyle{ruled}{labelfont=normalfont,labelsep=colon,strut=off} 
\floatstyle{ruled}
\newfloat{listing}{tb}{lst}{}
\floatname{listing}{Listing}

\usepackage{booktabs}
\usepackage{amsmath}  
\usepackage{amssymb}  

\newcommand{\methodname}{PATHOS-TTS}

\title{\methodname: Path-Specific Causal Emotion Editing Through Instruction Planning and Native Acoustic Conditioning}

\author{
    Zixun Sun\corresponding,
    Ruisi Ye,
    Zikai Huang,
    Zhou Zhao\corresponding,
    Mingye Xu
}
\affiliations{
    \{zixunsun, ruisiye, zikaihuang, kevinmyxu\}@tencent.com, zhaozhou@zju.edu.cn
}
\makeatletter
\def\@maketitle{%
  \def\aaai@theauthors{\if T\showauthors@on\@author\else Anonymous submission\fi}
  \newcounter{aaai@eqfn}\setcounter{aaai@eqfn}{0}%
  \newcounter{aaai@corrfn}\setcounter{aaai@corrfn}{0}%
  \newif\ifaaai@corrmulti\aaai@corrmultifalse
  \newsavebox{\titlearea}
  \sbox{\titlearea}{
    \let\footnote\relax\let\thanks\relax%
    \setcounter{footnote}{0}%
    \def\equalcontrib{%
      \ifnum\value{aaai@eqfn}=0%
        \footnote{These authors contributed equally.}%
        \setcounter{aaai@eqfn}{\value{footnote}}%
      \else%
        \footnotemark[\value{aaai@eqfn}]%
      \fi%
    }%
    \def\corresponding{%
      \ifnum\value{aaai@corrfn}=0%
        \footnote{Corresponding author.}%
        \setcounter{aaai@corrfn}{\value{footnote}}%
      \else%
        \footnotemark[\value{aaai@corrfn}]%
        \global\aaai@corrmultitrue
      \fi%
    }%
    \vbox{%
      \hsize\textwidth%
      \linewidth\hsize%
      \vskip 0.625in minus 0.125in%
      \centering%
      {\LARGE\bf \@title \par}%
      \vskip 0.1in plus 0.5fil minus 0.05in%
      {\Large{\textbf{\aaai@theauthors\ifhmode\\\fi}}}%
      \vskip .2em plus 0.25fil%
      {\normalsize \aaai@affiliations\ifhmode\\\fi}%
      \vskip 1em plus 2fil%
    }%
  }%
  \newlength\actualheight%
  \settoheight{\actualheight}{\usebox{\titlearea}}%
  \ifdim\actualheight>\titlebox%
    \setlength{\titlebox}{\actualheight}%
  \fi%
  \vbox to \titlebox {%
    \let\footnote\thanks\relax%
    \setcounter{footnote}{0}%
    \setcounter{aaai@eqfn}{0}%
    \setcounter{aaai@corrfn}{0}%
    \def\equalcontrib{%
      \ifnum\value{aaai@eqfn}=0%
        \footnote{These authors contributed equally.}%
        \setcounter{aaai@eqfn}{\value{footnote}}%
      \else%
        \footnotemark[\value{aaai@eqfn}]%
      \fi%
    }%
    \def\corresponding{%
      \ifnum\value{aaai@corrfn}=0%
        \footnote{Corresponding authors.}%
        \setcounter{aaai@corrfn}{\value{footnote}}%
      \else%
        \footnotemark[\value{aaai@corrfn}]%
      \fi%
    }
    \hsize\textwidth%
    \linewidth\hsize%
    \vskip 0.625in minus 0.125in%
    \centering%
    {\LARGE\bf \@title \par}%
    \vskip 0.1in plus 0.5fil minus 0.05in%
    {\Large{\textbf{\aaai@theauthors\ifhmode\\\fi}}}%
    \vskip .2em plus 0.25fil%
    {\normalsize \aaai@affiliations\ifhmode\\\fi}%
    \vskip 1em plus 2fil%
  }%
}%
\makeatother

\begin{document}
\maketitle
\begin{abstract}
Instruction-conditioned text-to-speech synthesis aims to
render the same text and speaker identity with different
expressive intents, yet recent token-based systems often
respond weakly to emotion requests despite producing natural
speech. We identify two breakpoints in the editing chain: an
emotion label underspecifies context-appropriate delivery
before planning, while a target-aware speech plan may lose
its affect during realization because the reference-derived
condition can retain source-affect cues alongside speaker
traits. The trait--state view of vocal production suggests that
expressive delivery is organized by a transient communicative
state but realized through acoustics that also carry stable
speaker characteristics, motivating coordinated control of
both speech-token planning and native acoustic conditioning.
We present \methodname{}, which combines a structured five-field
specification that conditions the speech-token plan on contextual delivery
cues with native-condition transport that preserves the same affect target
during acoustic realization. Experiments on held-out speakers
across three token-based TTS backbones show consistent
improvements in automatic and listener-rated target-affect
control. Overall, \methodname{} provides a unified,
architecture-aligned framework for carrying expressive intent
consistently from communicative specification through speech
planning to acoustic realization. The related material is available at \url{https://github.com/MM-Speech/PATHOS-TTS}.

\end{abstract}

\section{Introduction}

\begin{figure}[t!]
\centering
\includegraphics[width=\columnwidth]{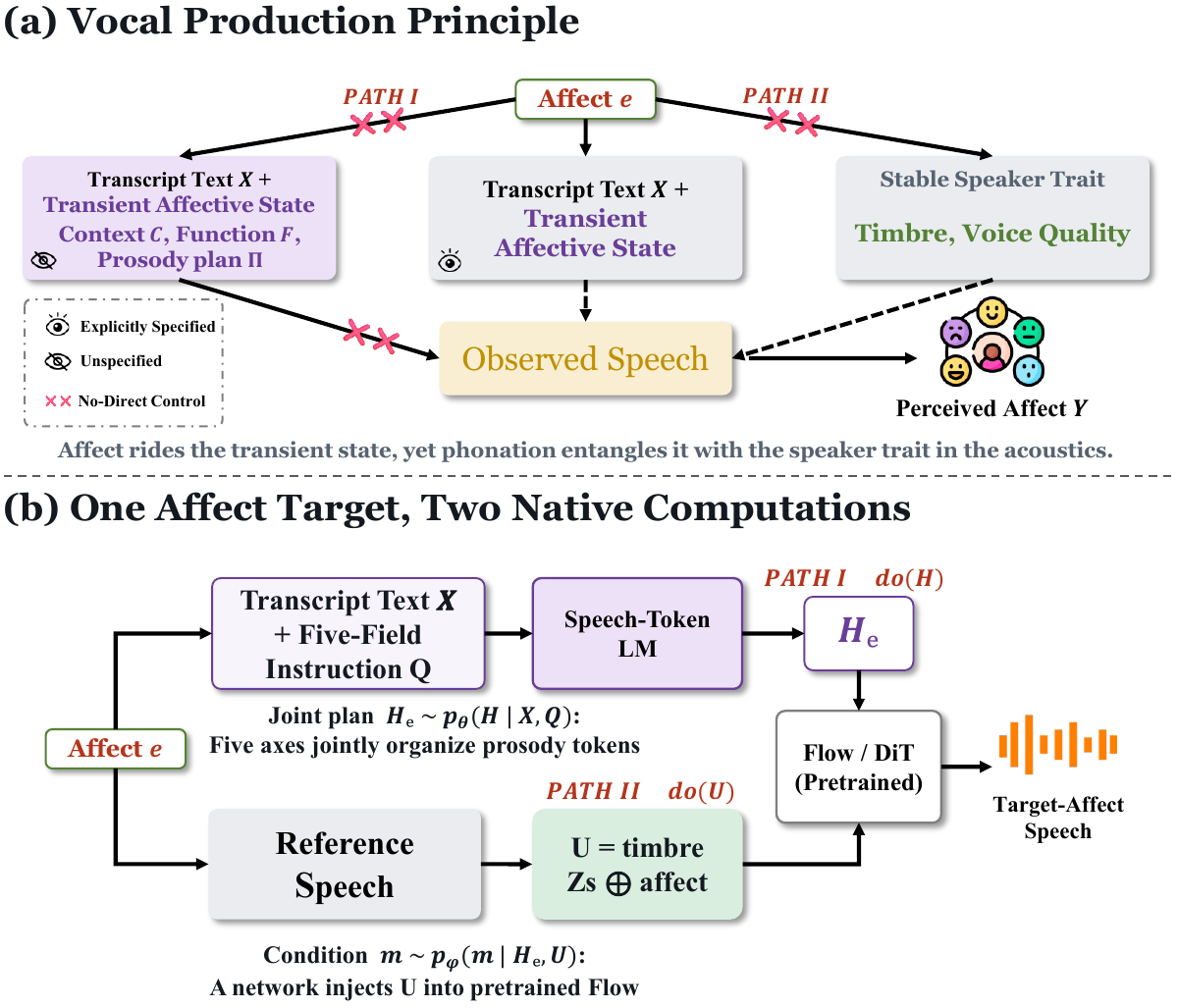}
\caption{Causal vocal-production view behind
\methodname{}, bridging the vocal-production principle to
two native affect-control interfaces in token-based TTS.
(a) The trait--state view distinguishes a transient
communicative state, which organizes context-compatible
affective delivery, from stable speaker traits, which shape
identity-related characteristics such as timbre and voice
quality; both contribute to observed speech and perceived
affect.
(b) \methodname{} maps one structured edit onto two native
computations: the instruction-guided speech-token plan $H_e$
(PATH I) and the native acoustic condition $U_e$ consumed by
the pretrained Flow/DiT (PATH II), carrying the same affect
target across speech-token planning and acoustic realization.}
\label{fig:gen-bridge}
\end{figure}


Instruction-conditioned text-to-speech synthesis aims to render the
same text and speaker identity with different expressive intents,
supporting applications such as character production and spoken
dialogue. Despite strong naturalness and speaker preservation, recent
token-based systems often produce limited differences across requested
emotions
\citep{du2024cosyvoice2,wang2025sparktts,zhou2025indextts2,
huang2025instructttseval,lin2026you}.
Faithful emotion editing must therefore vary affect under fixed text
and identity while producing context-appropriate delivery that remains
effective after acoustic realization.

Existing methods control emotion through prompts, learned representations, hidden activations, or additional acoustic modules \citep{guo2023prompttts,lyth2024parlertts,jeong2025ttsctrlnet,wang2026cocoemo,liu2026tedtts,wu2026emoinstructtts,zhang2026duet}.
Although their control sites differ, these methods are largely organized around how affect is represented or injected.
This view can obscure two distinct breakpoints in the causal chain.
An emotion label may underspecify the intended delivery before synthesis begins, and the planned affect may be attenuated when that delivery is rendered.
The central question is thus how to specify a context-appropriate affective plan and preserve it through the native computations of token-based TTS.

Vocal-production theory~\citep{schuller2013computational,eyben2016gemaps}
provides an organizing account of the delivery chain along which these two
breakpoints arise.
It distinguishes stable speaker traits from a transient
communicative state governing utterance delivery. Within this state,
context $C$ shapes communicative function $F$ (e.g., speech act and
pragmatic mode), which constrains prominence and prosodic plan
$\Pi$~\citep{xu2005speech,hellbernd2016prosody,
baumann2018prominent}. The plan is acoustically realized and perceived
by listeners as affect $Y$~\citep{scherer1986vocal,scherer2003vocal}.
Affect modulates prosody and phonation, while stable traits $Z_s$
determine timbre and habitual voice quality; observed speech thus
entangles transient affect with speaker characteristics.
Figure~\ref{fig:gen-bridge}(a) summarizes this trait--state view, which
we use as an organizational prior for emotion editing rather than an
identifiable causal model of human speech production~\citep{sun2025unifying}.

We operationalize the controllable part of this account as
the five-field specification
$Q_e=(Q_{\mathrm{sc}},Q_{\mathrm{act}},
Q_{\mathrm{prag}},Q_{\mathrm{pro}},e)$.
Scene instantiates context $C$, speech act and pragmatic mode
characterize communicative function $F$, prominence
constrains the prosodic plan, and $e$ denotes the requested
affect. The fields jointly specify delivery rather than acting
as independent causes; in our affect-editing evaluation, the
communicative fields define the matched context while $e$ is
varied.

Figure~\ref{fig:gen-bridge} maps these breakpoints onto token TTS: panel (a)
identifies information loss before planning and source-affect bias during
realization \citep{schuller2013computational}, and panel (b) assigns them to
complementary interventions on $H$ (PATH~I) and $U$ (PATH~II). At  planning
stage, a language model produces a speech-token plan $H_e$ that organizes
timing, phrasing, and prosody decisions associated with $\Pi$; at 
realization stage, a decoder renders $H$ under a reference-derived utterance
condition with $U$. Although designed for speaker conditioning, this native
condition $U$ need not be affect invariant and may retain source-correlated
affect and voice-quality information beyond stable identity
\citep{wang2023camplusplus}. Editing only the plan can therefore leave an
incompatible acoustic state unchanged, while editing only the condition cannot
revise decisions already encoded in tokens. Weak emotion following is
consequently not a single representation failure, but a mismatch between
causal structure of the requested edit and the computations that realize it.

Our key insight is to preserve communicative constraints during planning and carry the same affect target into realization. \methodname coordinates these native paths without adding an acoustic-conditioning branch.
The planning path derives five-field weak supervision from ordinary speech using frozen emotion2vec \citep{ma2023emotion2vec} and Qwen3-Omni annotators \citep{xu2025qwen3omni}.
Delivery-depth injection carries the complete specification to deep token-generation layers, and affect-counterfactual ranking penalizes plans that ignore the requested affect.
The realization path then transforms the reference-derived speaker condition toward the same affect within its native space.
Synthetic and real neutral-to-target pairs supervise this transformation, after which the Flow readout is adapted to the transformed condition.
Inference requires neither target speech nor a target-derived condition.

To evaluate the two paths separately and jointly, we cross unadapted and adapted planners with native and transformed conditions under the same request. The four matched assignments isolate planning, realization, and interaction contrasts.
Target-directed affect is calibrated against real emotional speech, while content accuracy, speaker preservation, and acoustic quality remain explicit constraints.
Experiments on held-out speakers validate the effectiveness of this causal editing paradigm across multiple token-based TTS backbones; matched path analysis shows that speech-token planning and acoustic realization provide complementary target-affect control.

Our main contributions are threefold:
\begin{itemize}
\item We map vocal-production mechanisms onto the computation graph of token-based TTS and derive within-system estimands for emotion-aware token planning, conditional acoustic realization, and their interaction.


\item We develop \methodname, which realizes the structured edit through a planning path with five-field weak supervision, delivery-depth injection, and affect-counterfactual ranking, then carries its affect target into a realization path that transforms the native Flow condition and adapts its acoustic readout.

\item We introduce a matched path evaluation protocol that separates planning, realization, and interaction effects. Extensive experiments across three token-based TTS backbones demonstrate the effectiveness of the proposed paradigm in target-affect control.
\end{itemize}

\section{Related Work}
\paragraph{Instruction and Context in TTS.}
Token TTS supports zero-shot and controllable generation
~\citep{du2024cosyvoice,du2024cosyvoice2,wang2025sparktts,zhou2025indextts2,wang2023pretrained,bai2023smart},
with natural-language control over style, speaker, diffusion, and
frozen-backbone affect~\citep{guo2023prompttts,yang2024instructtts,lyth2024parlertts,liu2023promptstyle,li2023styitts2,bott2024controlling,liu2026tedtts}
and benchmarks for compliance~\citep{huang2025instructttseval,lin2026you}.
Unlike these broad settings, we change affect while preserving text, identity,
and intent. Prosody encodes communicative function and prominence
~\citep{xu2005speech,hellbernd2016prosody,baumann2018prominent}, affect spans
pitch, intensity, timing, and voice quality
~\citep{scherer1986vocal,scherer2003vocal,schuller2013computational,eyben2016gemaps,zhao2023improved,lin2022multidistributed},
and dialogue TTS conditions delivery on history
~\citep{lee2023dailytalk,deng2024concss,liu2024emotion,wu2025diffcss,cong2021controllable}.
Since one emotion admits multiple deliveries, we fix scene, speech act,
pragmatic mode, and prominence, training with five-field instructions,
depth injection, and affect-counterfactual ranking.

\paragraph{Native-Stage Emotion Control.}
Existing controllers steer hidden states, auxiliary branches, emotion
representations, prosody variables, or local attention
~\citep{wang2026cocoemo,liu2026tedtts,jeong2025ttsctrlnet,wu2026emoinstructtts,zhang2026duet,mohanty2026causalprosody,inoue2025hierarchical,cho2024emosphere,wang2026word}.
A single intervention site cannot ensure a coherent counterfactual edit:
speech tokens govern timing and phrasing, while the reference condition
governs acoustic realization. \methodname{} routes the full specification to
the planner and the same affect target to the native Flow condition, aligning
both stages without an auxiliary branch. EmoKnob~\citep{chen2024emoknob}
likewise edits emotion directions in the expressive speaker space of a
voice-cloning model; we differ by learning a transport in that space, adapting
the decoder readout, and coordinating both with token planning under a matched
factorial analysis.

\section{Architecture-Aligned Formulation}

\begin{figure}[t]
\centering
\includegraphics[width=\columnwidth]{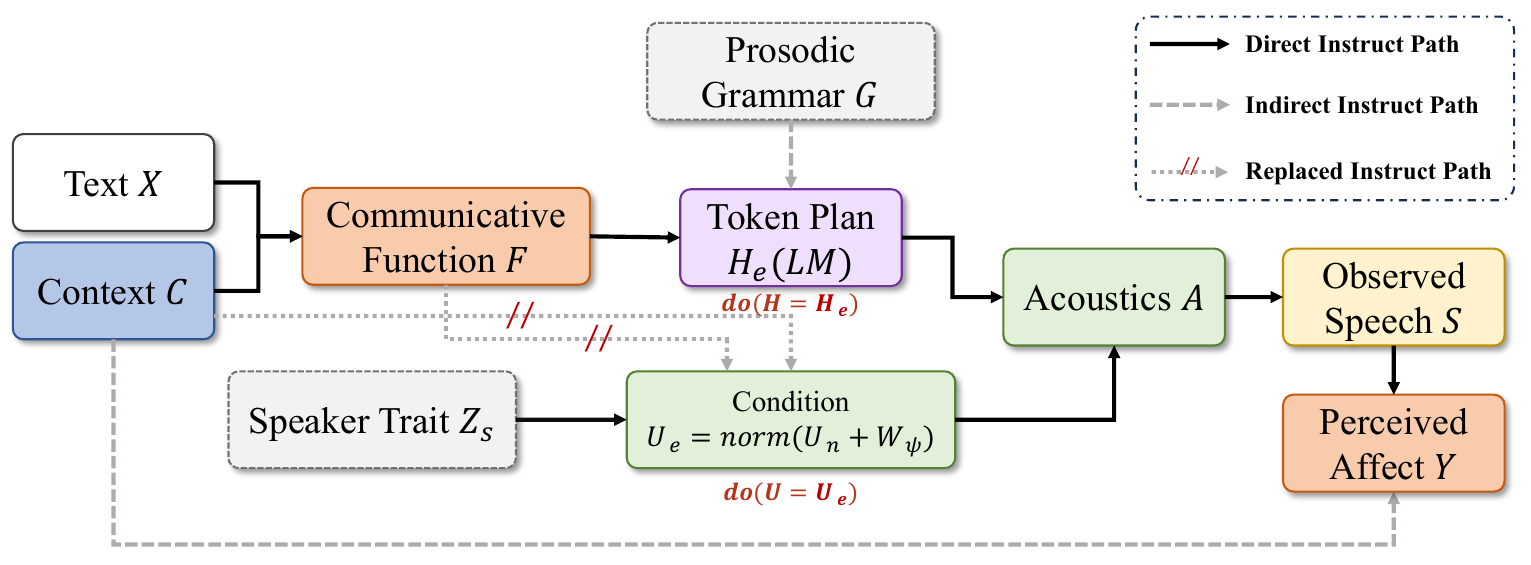}
\caption{Within-synthesizer intervention graph. Context $C$ and
function $F$ are common causes of the token plan $H$ and utterance
condition $U$, while speaker traits $Z_s$ also enter $U$.
\methodname \quad intervenes on planning via $\mathrm{do}(H{=}H_e)$ and on
realization via $\mathrm{do}(U{=}U_e)$; crossed edges denote replaced
natural dependencies. The reference embedding $U_n$ is retained, with
identity preservation evaluated empirically.}
\label{fig:scm}
\end{figure}


\paragraph{Vocal-Production Prior.}
Figure~\ref{fig:gen-bridge}(a) summarizes the
vocal-production account used in this work. Interaction
context $C$, communicative function $F$, and affect $e$
constrain the prosodic plan $\Pi$, whereas affect and stable
speaker traits $Z_s$ jointly shape the phonation state $V$.
The plan and phonation state are realized as acoustics $m$,
from which a listener perceives affect $Y$. This account
separates communicative planning from acoustic realization
while recognizing that affect and speaker identity coexist in
the observed signal. We use it as an organizational prior,
not as an identifiable structural causal model of human
speech production.


\paragraph{Mapping to Native TTS Variables.}
We operationalize the controllable specification as
\begin{equation}
Q_e=(Q_{\mathrm{sc}},Q_{\mathrm{act}},
Q_{\mathrm{prag}},Q_{\mathrm{pro}},e),
\label{eq:editing-specification}
\end{equation}
where the fields specify scene, speech act, pragmatic mode,
prominence, and affect. In token-based TTS, the
speech-token plan $H$ represents the timing, phrasing, and
prosodic organization associated with $\Pi$, while the
reference-derived utterance condition $U$ encodes an
affect-bearing phonation state and speaker traits. PATHOS-TTS models
\begin{align}
H_e &\sim p_\theta(H \mid X, Q_e)
&& \mathrm{do}(H=H_e),
\label{eq:lm-plan}\\
U_e &= \mathrm{Norm}\!\bigl(U_N + W_\psi(U_N, e)\bigr)
&& \mathrm{do}(U=U_e),
\label{eq:condition-transport}\\
m_e &\sim p_\phi(m \mid H_e, U_e)
&& \text{ }
\label{eq:flow-realization}
\end{align}
Here $\mathrm{Norm}(\cdot)$ renormalizes the transported condition to the
$\ell_2$ norm of $U_N$, so that editing changes the condition's direction while
preserving its overall magnitude.
Where $U_N=g(S_N)$ is extracted from reference speech,
$p_\theta$ is the autoregressive planner, $W_\psi$ is the
affect-conditioned transport network, and $p_\phi$ is the
pretrained conditional decoder.
Editing only $H$ can leave  the decoder conditioned on a
source-affect state, whereas editing only $U$ cannot revise
prosodic decisions already encoded in the token plan. The two
variables therefore expose complementary native control
interfaces.

\paragraph{Path-Specific Assignments.}
We write $\mu(h,u;w)$ for the expected voice-only target-affect score when text,
context, reference, and decoding are fixed at $w$, while the system is assigned
$\mathrm{do}(H=h)$ and $\mathrm{do}(U=u)$. Crossing the planner assignment
(unadapted $N$ vs.\ adapted $T$) with the acoustic-condition assignment
(native $N$ vs.\ transported $T$) yields four matched outputs:
\begin{equation}
\begin{aligned}
NN&=(H_{\mathrm{un}},U_{\mathrm{nat}}), & TN&=(H_{\mathrm{ad}},U_{\mathrm{nat}}),\\
NT&=(H_{\mathrm{un}},U_{\mathrm{tr}}), & TT&=(H_{\mathrm{ad}},U_{\mathrm{tr}}).
\end{aligned}
\label{eq:four-cells}
\end{equation}
The planning effect is $TN-NN$, the acoustic-realization effect is $NT-NN$, and
the interaction is
\begin{equation}
\delta_{\rm int}=TT-TN-NT+NN.
\label{eq:interaction}
\end{equation}
Under consistency, support for all four assignments, identical decoding,
matched references, and paired outcome measurement, these contrasts give a
factorial decomposition into a planning effect, an acoustic-realization
effect, and their interaction \emph{inside the synthesizer}. They do not
identify the natural causal effect of human emotion from observational speech.



\paragraph{Why the Native Conditioning Space?}
The condition $U$ has been consumed by Speech Decoder (e.g. Flow in CosyVoice3 \citep{du2025cosyvoice3})  throughout
pretraining and therefore already provides a valid interface
to acoustic realization. PATHOS-TTS learns an
affect-conditioned displacement within this established
space rather than introducing a new conditioning branch that
the decoder must learn to interpret from limited paired data.
Because $U$ may entangle affect with speaker characteristics,
identity preservation remains an empirical constraint rather
than an assumption.

\section{Method}\label{sec:method}
\begin{figure*}[t]
\centering
\includegraphics[width=\textwidth]{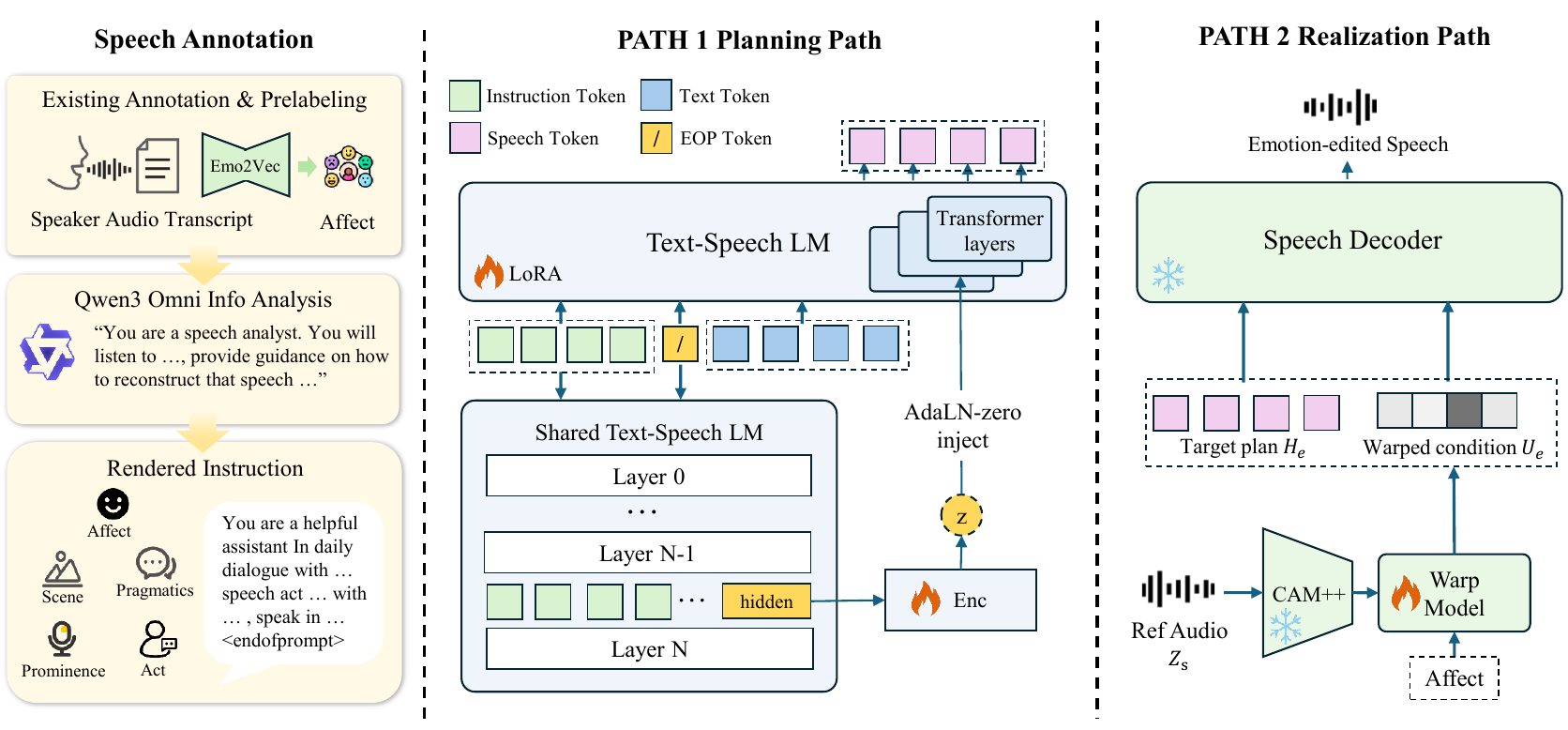}
\caption{\methodname{} maps one structured edit onto the two native stages of token-based TTS.
The planning path converts the full specification into a target speech-token plan.
The realization path transports the reference-derived condition toward the same affect before both variables enter the pretrained speech decoder.}
\label{fig:overview}
\end{figure*}

PATHOS-TTS implements $\mathrm{do}(H=H_e)$ through an
instruction-conditioned token planner and $\mathrm{do}(U=U_e)$ through
native-condition transport. Figure~\ref{fig:overview} summarizes their
supervision, optimization, and joint inference.

\subsection{Planning Path}\label{sec:token-planning}

\paragraph{Weak Supervision.}
Frozen annotators recover Eq.~\ref{eq:editing-specification} from ordinary speech and transcripts.
For the ESD benchmark, the affect label $e$ is the original human gold
annotation; emotion2vec is used only to weakly label affect on the unlabeled
general-domain pool, to gate synthetic pairs, and to compute affect metrics.
Qwen3-Omni extracts $Q_{\mathrm{sc}}$, $Q_{\mathrm{act}}$, $Q_{\mathrm{prag}}$,
and $Q_{\mathrm{pro}}$ conditioned on $e$.
A deterministic renderer converts $Q_e$ into a natural-language \texttt{instruct\_token} prefix paired with observed tokens $H$.
This process requires no corpus-specific annotation of the five fields.

\paragraph{Depth Injection.}
Let $\mathbf s_{\mathrm{EOP}}$ denote the hidden state of the terminal \texttt{<|endofprompt|>} token.
Because it attends to the preceding instruction, it summarizes the requested delivery.
The depth injector produces:
\begin{equation}
\mathbf z =
\operatorname{Enc}_{\omega}
\left(
\mathbf s_{\mathrm{EOP}}
\right),
\label{eq:eop-intent}
\end{equation}
where $\mathbf z$ matches the language model's hidden width and $\omega$ parameterizes the encoder.
Blocks nearest the speech-token head receive $\mathbf z$ through gated
AdaLN-inspired affine modulation: layer normalization is applied inside the
instruction encoder, while the learned scale and bias modulate the decoder
blocks as
\begin{equation}
\mathbf h_l
\leftarrow
\mathbf h_l+
\tanh(g_l)
\left[
\boldsymbol{\gamma}_l(\mathbf z)\odot\mathbf h_l+
\boldsymbol{\beta}_l(\mathbf z)
\right],
 \quad l\in\mathcal D,
\label{eq:intent-feedback}
\end{equation}
where $\mathbf h_l$ is the activation of block $l$, $\mathcal D$ the modulated blocks, $(\boldsymbol{\gamma}_l,\boldsymbol{\beta}_l)$ learned affine maps.
Here, $g_l$ is a learned scalar gate initialized to zero, and $\tanh(g_l)$ is its bounded modulation strength.
Zero-initialized modulation preserves the pretrained computation at the start of adaptation.
The deep layers thus access the complete specification without relying on prefix propagation alone.

\paragraph{Counterfactual Ranking.}
Likelihood training does not require an observed sequence to favor its factual affect over alternatives.
For factual instruction $Q^{+}=Q_{e^{+}}$, we construct $Q^{-}=Q_{e^{-}}$ with $e^{-}\neq e^{+}$ by changing only affect.
The text $X$, tokens $H=(h_1,\ldots,h_{|H|})$, and retained fields remain fixed.
The length-normalized token loss is:
\begin{equation}
\ell(H;X,Q)
=
-\frac{1}{|H|}
\sum_{t=1}^{|H|}
\log p_\theta
\left(
h_t\mid h_{<t},X,Q
\right).
\label{eq:token-nll}
\end{equation}
We impose the factual-over-counterfactual ranking objective:
\begin{equation}
\mathcal L_{\mathrm{cf}}
=
\left[
\rho+
\ell(H;X,Q^{+})
-
\ell(H;X,Q^{-})
\right]_{+},
\label{eq:counterfactual-ranking}
\end{equation}
where $\rho$ is the ranking margin.
Both instructions share the prefix and depth injection pathway, localizing the contrast to affect.
The planning objective is:
\begin{equation}
\mathcal L_{\mathrm{plan}}
=
\underbrace{\ell(H;X,Q^{+})}_{\mathcal L_{\mathrm{AR}}}
+
\lambda_{\mathrm{cf}}\mathcal L_{\mathrm{cf}}.
\label{eq:planning-objective}
\end{equation}
The language model is adapted with LoRA \cite{hu2022lora} jointly with the depth injector and modulation parameters.
The objective therefore combines token fidelity with explicit affect discrimination.

\subsection{Realization Path}
\label{sec:acoustic-realization}
The speech decoder does not read $Q_e$ directly.
It renders $H_e$ under $U_N$, which may retain source-correlated affect and voice quality.
The realization path addresses this second breakpoint by transforming the decoder's native condition.
We illustrate this paradigm below using CosyVoice3's Flow decoder \citep{du2025cosyvoice3} as a concrete example.

\paragraph{Native-Condition Transport.}
For $U_N\in\mathbb R^{192}$ and target affect $e$, residual network $W_\psi$ predicts a displacement in the native CAM++ \cite{wang2023camplusplus} space according to Eq.~\ref{eq:condition-transport}.
Normalization preserves the scale of native embeddings, after which the original CAM++ projection passes $U_e$ to Flow.
The decoder therefore receives the edit through an established interface rather than a new conditioning branch.

\paragraph{Matched Supervision.}
Synthetic and real pairs supervise transport from $U_N$ to target condition $U_T$.
Synthetic pairs retain text and the zero-shot speaker prompt while replacing a no-target instruction with a target-affect instruction.
Frozen emotion2vec verifies the response, and frozen CAM++ extracts $(U_N,e,U_T)$ to initialize transport in the native space.
Real same-speaker and same-sentence neutral-to-target recordings then refine the mapping.
The neutral recording supplies $U_N$ and source tokens $H$, while the target recording supplies training-only condition $U_T$ and mel spectrogram $\mathbf m_T$.
Matching speaker and content restricts variation unrelated to affect.

The transport network is first optimized with:
\begin{equation}
\mathcal L_{\mathrm{map}}
=
1-\cos(U_e,U_T)
+
\lambda_{\mathrm{mse}}
\left\lVert U_e-U_T\right\rVert_2^2.
\label{eq:mapping-objective}
\end{equation}
The cosine term aligns direction, while the MSE term aligns the paired target state.
Because condition-space alignment does not determine Flow's acoustic readout, we adapt the decoder with:
\begin{equation}
\mathcal L_{\mathrm{real}}
=
\mathcal L_{\mathrm{CFM}}
\left(
\mathbf m_T\mid H,U_e
\right).
\label{eq:realization-objective}
\end{equation}
Here $\mathcal L_{\mathrm{CFM}}$ is the conditional flow-matching loss.
The source plan $H$ is length-aligned to  target mel $\mathbf m_T$
(e.g., by duration resampling / DTW) before  flow-matching loss is computed.
The transport network remains fixed, separating condition mapping from acoustic readout.
Because native conditions can entangle affect and speaker characteristics, evaluation treats speaker preservation as an explicit constraint.


\subsection{Training and Inference}
\label{sec:training-inference}
Planning is optimized with $\mathcal L_{\mathrm{plan}}$ on weakly structured
speech-token pairs. Realization is trained in two stages: $W_\psi$ first learns
condition transport with $\mathcal L_{\mathrm{map}}$, then remains fixed while
$\mathcal L_{\mathrm{real}}$ adapts the speech decoder readout.

At inference, the planner samples $H_e$ from $(X,Q_e)$, the transport network
derives $U_e$ from $(U_N,e)$, and the speech decoder synthesizes $\mathbf m_e$
from $(H_e,U_e)$; only text $X$, specification $Q_e$, and source speech $S_N$ are
required, while the paired targets $U_T$ and $\mathbf m_T$ are training-only.
Independent assignment of $H_e$ and $U_e$ enables the matched planning,
realization, and interaction analysis used in evaluation.

\section{Experiments}

\subsection{Evaluation Framework}
Quality metrics (intelligibility, speaker preservation, naturalness) do not establish whether the requested affect is realized: target-label accuracy permits well-separated but misaligned clusters, and learned-probe gains need not match real-speech acoustics. We therefore assess target-label correctness and agreement with real-speech affect in emotion2vec space, plus probe-independent acoustic alignment calibrated directly from paired real speech.

\paragraph{Affect-Space Evaluation.}


With neutral as anchor and four non-neutral affects as edit targets, frozen
emotion2vec gives class probabilities $p(k\mid a_{i,e})$ and embeddings
$z_{i,e}$ for generated audio $a_{i,e}$; we report target affect accuracy
(TAA), macro-F1, and target affect probability (TAP).

To test whether synthesis recovers real affect geometry, we compare
between- with within-affect dispersion using per-emotion centroids $\mu_e$
and global centroid $\mu$:
\begin{equation}
S_{\rm sep}=\frac{\frac1{|\mathcal E|}\sum_e\|\mu_e-\mu\|_2^2}
{\frac1{|\mathcal E|}\sum_e\frac1{N_e}\sum_i\|z_{i,e}-\mu_e\|_2^2},
\quad
S_{\rm rel}=\frac{S_{\rm sep}^{\rm synth}}{S_{\rm sep}^{\rm real\ ESD}}.
\label{eq:sep}
\end{equation}

$S_{\rm rel}$ is the fraction of real-ESD separation recovered; to rule out
label swapping, we compare paired neutral-to-target directions:
\begin{equation}
A_e=\cos\left(d_e^{\rm synth},d_e^{\rm real}\right),\quad
d_e=\mathbb E[z_e-z_{\rm neutral}].
\label{eq:align}
\end{equation}

E-SIM is the mean cosine between each synthesized embedding and its matched
real target-affect embedding.

\paragraph{Probe-Independent Acoustic Alignment.}
To rule out probe-only gains, we define a strict DSP hit rate (SDHR) from
paired real ESD speech. Four descriptors with significant neutral-to-target
shifts across all targets---mean $F_0$, $F_0$ standard deviation, $F_0$ range,
and RMS dynamic range---define $16$ affect--descriptor cells whose directions
are fixed before evaluation. A cell is a hit when the synthetic shift follows
the pre-specified direction and a one-sided paired Wilcoxon survives Holm
correction over $16$ comparisons; SDHR is the hit fraction (details in supplement).

\begin{table*}[t]
\centering
\begingroup
\small
\setlength{\tabcolsep}{2pt}
\renewcommand{\arraystretch}{1.0}
\begin{tabular*}{0.995\textwidth}{@{\extracolsep{\fill}}ll*{11}{c}@{}}
\toprule
Backbone & Variant &
TAA$\uparrow$ & Macro-F1$\uparrow$ & TAP$\uparrow$ & $A_e$$\uparrow$ & $S_{\rm rel}$$\uparrow$ & E-SIM$\uparrow$ & WER$\downarrow$ & SpkSim$\uparrow$  &
Emo.-MOS$\uparrow$ & Nat.-MOS$\uparrow$ & Spk.-MOS$\uparrow$\\
\midrule
CosyVoice3 & official instruction &
0.348 & 0.404 & 0.351 & 0.818 & 0.069 & 0.578 &
0.049 & \textbf{0.919} &
2.62 & 3.38 & 3.60\\
& CoCoEmo &
0.137 & 0.208 & 0.136 & 0.514 & 0.051 & 0.692 &
0.059 & 0.891 & 
2.45 & 3.24 & 3.69\\
& \textbf{\methodname{}} &
\textbf{0.694} & \textbf{0.788} & \textbf{0.693} & \textbf{0.934} & \textbf{0.550} & \textbf{0.800} &
\textbf{0.040} & 0.890 &
\textbf{3.71} & \textbf{3.63} & \textbf{3.70}\\
\midrule
IndexTTS2 & official instruction &
0.548 & 0.490 & 0.548 & 0.874 & 0.487 & 0.805 &
\textbf{0.045} & {0.890}  &
3.53 & 3.24 & 2.77\\
& CoCoEmo &
0.141 & 0.235 & 0.140 & 0.549 & 0.167 & 0.704 &
0.046 & 0.889 &
2.66 & 3.30 & \textbf{4.05}\\
& \textbf{\methodname{}} &
\textbf{0.703} & \textbf{0.772} & \textbf{0.694} & \textbf{0.928} & \textbf{0.755} & \textbf{0.835} &
0.048 & \textbf{0.901} &
\textbf{3.71} & \textbf{3.68} & 3.13\\
\midrule
Qwen3-TTS & official instruction &
0.144 & 0.205 & 0.143 & 0.802 & 0.020 & 0.666 &
0.043 & \textbf{0.895}  &
3.03 & 3.50 & 3.88\\
& \textbf{\methodname{}} &
\textbf{0.218} & \textbf{0.274} & \textbf{0.217} & \textbf{0.873} & \textbf{0.024} & \textbf{0.693} &
\textbf{0.041} & 0.890 &
\textbf{3.28} & \textbf{3.66} & \textbf{3.93}\\
\bottomrule
\end{tabular*}
\par
\endgroup
\caption{Multi-backbone comparison on held-out ESD. Consistent improvements across backbones support the applicability of our editing paradigm to different token-based TTS architectures. 
}
\label{tab:main}
\end{table*}

\subsection{Experimental Setup}
\paragraph{Dataset and Baselines.}
The paired directional analyses use $536$ matched neutral--target pairs
from the held-out ESD benchmark \citep{zhou2021esd}.

CosyVoice3 is the primary backbone because it exposes both the speech-token
planner and native acoustic condition, enabling the matched dual-path
intervention. 
IndexTTS2 \citep{zhou2025indextts2} and Qwen3-TTS \citep{hu2026qwen3tts} test
cross-backbone robustness. Baselines are each backbone's official instruction
interface, an instruction-only fine-tuning control, and CoCoEmo where a
compatible steering site exists (CosyVoice3 and IndexTTS2, not Qwen3-TTS).
CoCoEmo intervenes at layer-17/20 attention outputs on CosyVoice3 (selected
on the training split by a discriminability probe) and released layer-6/8/1
vectors on IndexTTS2, with default $\alpha=3$. On neutral-excluded ESD test
speech, the frozen emotion2vec head reaches $0.759/0.732$ micro/macro
accuracy and the leave-one-out embedding-anchor classifier $0.856/0.852$,
providing real-speech references for the learned-probe metrics.

\paragraph{Cross-Backbone Implementation.}
For IndexTTS2, a two-layer instruction encoder maps the five-field prompt to
an intent vector modulating GPT blocks 16--23 via gated AdaLN-inspired
modulation ($+7.5$M parameters, $8.4$k steps), replacing the native
8-dimensional emotion vector. For Qwen3-TTS, the prompt enters via its native instruction
prefix and an auxiliary pass reads the $\langle\mathrm{im\_end}\rangle$ state to
modulate talker layers 20--27. The speaker encoder is frozen in both, and a
counterfactual pass swaps only the affect.

\begin{table}[t]
\centering
\setlength{\tabcolsep}{1.5pt}
\renewcommand{\arraystretch}{1.05}
\resizebox{\columnwidth}{!}{%
\begin{tabular}{@{}llcccccccc@{}}
\toprule
Path & Prompt &
TAA$\uparrow$ & F1$\uparrow$ & TAP$\uparrow$ & $A_e$$\uparrow$ & ESIM$\uparrow$ &
WER$\downarrow$ & SpkSim$\uparrow$ & SDHR$\uparrow$\\
\midrule
NN & plain &
0.022 & 0.039 & 0.026 & -- & 0.498 &
0.046 & 0.916 & 0.250\\
NN & instr. &
0.139 & 0.204 & 0.142 & 0.595 & 0.584 &
0.040 & \textbf{0.924} & 0.625\\
\midrule
NT & plain &
0.052 & 0.088 & 0.059 & -- & 0.558 &
0.060 & 0.892 & 0.250\\
NT & instr. &
0.291 & 0.356 & 0.289 & 0.783 & 0.623 &
\textbf{0.039} & 0.861 & 0.875 \\
\midrule
TN & instr. &
0.576 & 0.678 & 0.577 & 0.919 & 0.759 &
0.042 & 0.874 & \textbf{0.938}\\
TT & instr. &
\textbf{0.694} & \textbf{0.788} & \textbf{0.693} & \textbf{0.934} & \textbf{0.800} &
0.040 & 0.890 & \textbf{0.938}\\
\bottomrule
\end{tabular}%
}
\caption{CosyVoice3 path ablation. Plain: no target affect (unlike Table~\ref{tab:main}); instr.: five-field prompt. TN/TT use the adapted planner. ``--'': $A_e$ unavailable under plain.}
\label{tab:ablation_cv3}
\end{table}

\paragraph{Fidelity Metrics and Statistical Testing.}

Intelligibility is word error rate (WER) with Whisper \cite{radford2023robust}.
Speaker preservation is the cosine similarity between synthesized speech and
its neutral reference in WavLM \cite{chen2022wavlm} space, independent of the
CAM++ condition. Unless noted, uncertainty intervals and system comparisons
use paired bootstrap over matched speaker--text cases; speaker similarity is
used only for paired within-backbone comparison and non-inferiority to each
official interface, not cross-backbone ranking. Details are in the supplement.

\paragraph{Human Evaluation.}

We separately evaluate annotation reliability and synthesized speech. For
annotation validation, professional evaluators judge whether the affect
annotations of $60$ randomly sampled ESD \cite{zhou2021esd} and Emilia
\cite{he2025emilia} recordings are perceptually acceptable. For synthesis,
listeners rate emotion consistency, naturalness, and speaker similarity on
five-point scales: emotion and naturalness on $20$ matched ESD cases, and
speaker similarity on $20$ LibriSpeech \cite{panayotov2015librispeech} cases.
System identities are hidden and presentation order randomized; detailed
protocols and paired statistics are in  supplementary material.


\paragraph{Data and Compute.}
CosyVoice3 planner controls use ESD training examples with gold affect labels,
without Stage-C filtering; the two synthetic-pair sets retain
$73{,}450/8{,}488$ and $120{,}702/13{,}659$ train/dev pairs after emotion2vec
gating at $0.70$ or above (Supplementary Table~6). Controls share the base
checkpoint, update count, and TT setting on an $8\times$H20 server, using LoRA
on query/key/value/output projections of 24 blocks ($r=8$, $\alpha=16$,
dropout $0.1$). Depth injection modulates the last eight blocks and CF-NLL adds
a negative pass per update, bringing the full control to $16.35\text{M}$
trainable parameters and $\sim 20$ GPU-hours (equal updates $\neq$ equal compute).

\begin{table}[t]
\centering
\begingroup
\small
\setlength{\tabcolsep}{1.25pt}
\begin{tabular}{@{}l ccc|ccc@{}}
\toprule
& \multicolumn{3}{c|}{Flow-fixed} & \multicolumn{3}{c}{Full TT} \\
\cmidrule(lr){2-4} \cmidrule(lr){5-7}
Planner & TAA$\uparrow$ & F1$\uparrow$ & SDHR$\uparrow$
        & TAA$\uparrow$ & F1$\uparrow$ & SDHR$\uparrow$ \\
\midrule
\shortstack[l]{Causal instr.\ /\\instruction-only} & 0.378 & 0.369 & 11/16 & 0.504 & 0.596 & 13/16 \\
\quad + Depth           & 0.423 & 0.547 & 13/16 & 0.666 & 0.758 & 14/16 \\
\quad + CF-NLL          & 0.412 & 0.540 & 13/16 & 0.632 & 0.740 & 14/16 \\
\quad + Depth + CF-NLL  & \textbf{0.576} & \textbf{0.678} & 15/16
                        & \textbf{0.694} & \textbf{0.788} & 15/16 \\
\midrule
Shuffled order          & 0.335 & 0.474 & 11/16 & 0.499 & 0.578 & 13/16 \\
\bottomrule
\end{tabular}
\par
\endgroup
\caption{Planning-component ablations under two settings:
\textit{Flow-fixed} (speaker condition fixed) and \textit{Full TT}
(after acoustic realization in the final system), sharing the same
planner components. SDHR is strict hits over 16 affect--descriptor cells.}
\label{tab:ablation_lm}
\end{table}

\subsection{Main Results}
\paragraph{Multi-backbone Comparison.}
Table~\ref{tab:main} compares official interfaces, CoCoEmo, and
\methodname{} under the same protocol. 
\methodname{} consistently improves TAA and macro-F1 across all three
backbones (CosyVoice3 gains $0.346$/$0.384$, IndexTTS2 $0.282$ macro-F1, Qwen3-TTS
smaller but consistent), while WER stays stable---supporting generality across
architectures.
The modest SpkSim decrease is expected because the CAM++ embedding is also
edited to accommodate emotion-related timbre variation, while Spk-MOS stays
high; IndexTTS2 and Qwen3-TTS use planning-path fine-tuning alone.
At default steering, \methodname{} exceeds CoCoEmo in TAA by $0.557$ on
CosyVoice3 and $0.562$ on IndexTTS2. We select $\alpha$ on a disjoint
development split under a fixed quality constraint and evaluate once on the
test set: tuned CoCoEmo reaches TAA/macro-F1 of $0.229/0.310$ (CosyVoice3) and
$0.445/0.559$ (IndexTTS2), versus $0.694/0.788$ and $0.703/0.772$ for
\methodname{}.
The IndexTTS2 gain without native-condition warp extends
beyond dual-path CosyVoice3, supporting supervised target-aware planning over
fixed activation steering.

\paragraph{Affect-Space Agreement.}
On CosyVoice3, \methodname{} raises $A_e$ from $0.818$ to $0.934$,
$S_{\rm rel}$ from $0.069$ to $0.550$, and E-SIM from $0.578$ to $0.800$,
indicating stronger target direction, separation, and utterance-level agreement;
IndexTTS2 improves in both $A_e$ and $S_{\rm rel}$. On Qwen3-TTS, $A_e$ rises
from $0.802$ to $0.873$ while $S_{\rm rel}$ is nearly unchanged: planning
adaptation improves target direction without comparably stronger
separation, showing their complementary roles.

\paragraph{Emotion2vec-Independent Validation.}
Qwen3-Omni (weakly labeling context fields in training)
judged four affects from audio alone, without transcripts or target labels,
and never selected pairs. On $536$ pairs, TAA rose from $28.35\%$
for the official CosyVoice3 interface to $44.59\%$ for
\methodname{} ($+16.24$ pp; $95\%$ CI $[12.97, 19.69]$). On $16$ real-ESD
acoustic directions, DSP-only SDHR was $10/16$, $14/16$, $15/16$, and
$15/16$ for NN, NT, TN, and TT.

\paragraph{Human Evaluation.}
As Table~\ref{tab:main} shows, \methodname{} obtains the highest mean
emotion-consistency rating on all three backbones.
The one fidelity cost is speaker similarity: on 536 matched ESD pairs,
WavLM similarity for \methodname{} is below the official CosyVoice3 interface
($0.8899$ vs.\ $0.9193$; paired difference $-0.0294$, $95\%$ CI
$[-0.0342,-0.0244]$), a difference rather than evidence of non-inferiority.
For data validation, professional raters accept $84.6\%$ of Emilia
and $72.3\%$ of ESD affect labels.

\subsection{Ablation Study}

\begin{figure}[t]
\centering
\includegraphics[width=\columnwidth]{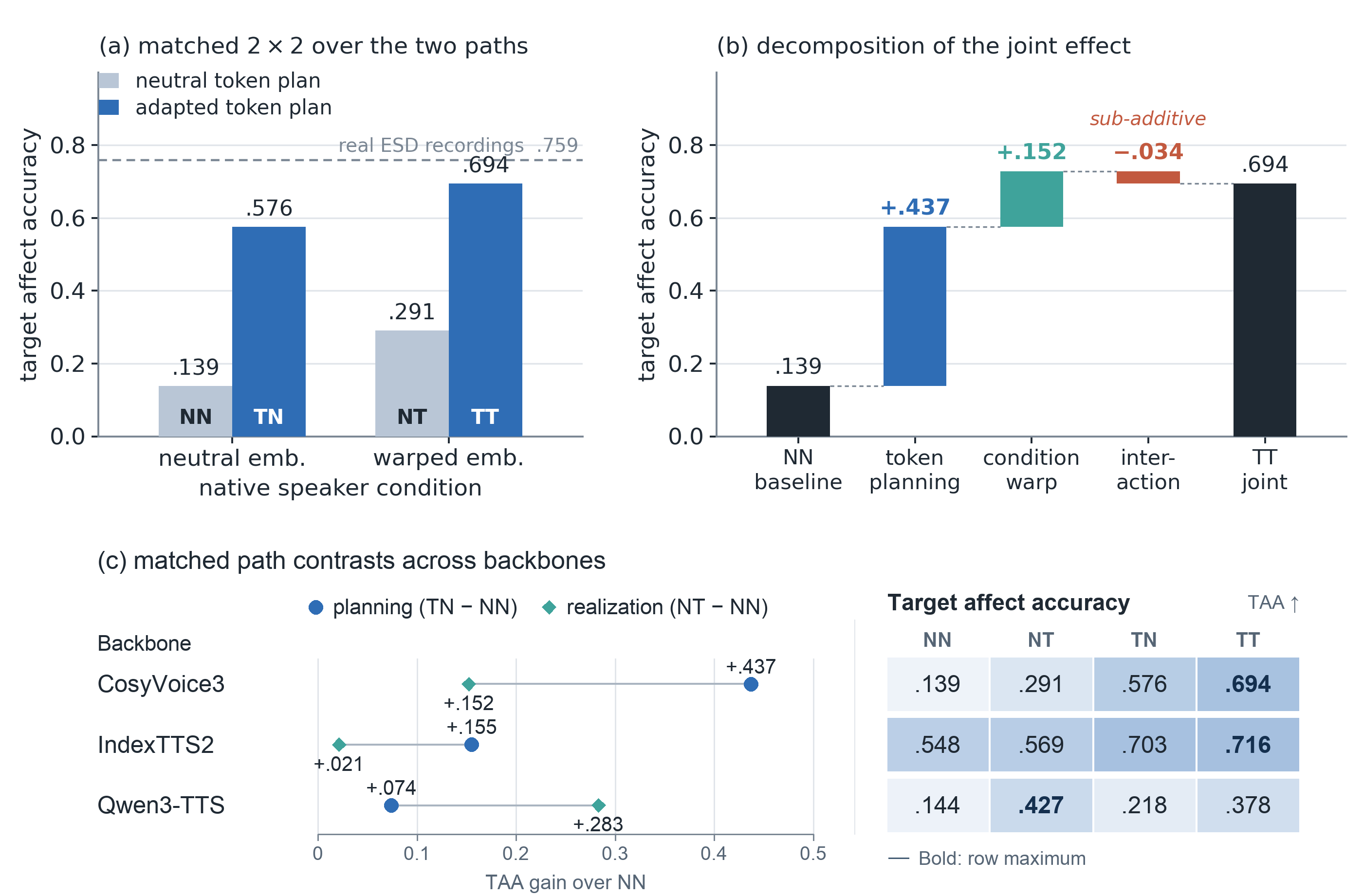}
\caption{Matched path interventions. (a) CosyVoice3 TAA (Table~\ref{tab:ablation_cv3}) with real ESD as reference. (b) CosyVoice3 joint gain split into planning ($TN-NN$), realization ($NT-NN$), and interaction ($TT-TN-NT+NN$). (c) Single-path gains over NN and four-condition TAA per backbone.}
\label{fig:path_attribution}
\end{figure}

\paragraph{Matched Path Attribution.}
Table~\ref{tab:ablation_cv3} and Fig.~\ref{fig:path_attribution} report the
four matched assignments (NN/NT/TN/TT), indexing planner state first and
speaker condition second. Plain-prompt rows are diagnostics; path effects use
instruction-conditioned NN/NT and adapted TN/TT rows.

Unlike Table~\ref{tab:main}'s official emotion prompt, \emph{plain} specifies no target affect; \emph{instr.} supplies five fields to either planner. The five-field instruction improves affect under both NN and NT yet stays
below the adapted planner, so instruction content alone does not account for
the planner gain. Relative to instruction-conditioned NN, planning and
realization each improve affect with a sub-additive interaction
(Fig.~\ref{fig:path_attribution}(b)); the smaller warp gain under the plain
prompt shows acoustic editing benefits from target-aware LM guidance.
WER remains stable. Fig.~\ref{fig:path_attribution}(c) reports the
matched analysis on IndexTTS2 and Qwen3-TTS, where planner adaptation
raises TAA from $0.548$ to $0.703$ and from $0.144$ to $0.218$,
respectively. On Qwen3-TTS realization dominates ($+0.387$ under readout
adaptation). On Qwen3-TTS, NT exceeds TT with the frozen readout
($0.427$ vs.\ $0.378$), whereas TT exceeds NT with the adapted readout
($0.560$ vs.\ $0.531$). Planning dominates on CosyVoice3 and IndexTTS2, where the
decoder consumes the acoustic condition, whereas realization dominates on
Qwen3-TTS, where the LM consumes it.

\paragraph{Contextual-Field Utility.}
To isolate the four contextual fields beyond affect-only fine-tuning, we
retrain an affect-only planner and four leave-one-field-out planners from
the same checkpoint, data, and budget, evaluating them under
TT with native, untemplated instructions (Table~\ref{tab:field-ablation}).
These contrasts isolate \emph{field content} rather than prompt length or
format, controlled below; relative to full five-field tuning,
dropping any field lowers target-affect metrics. In a template-matched
CV3 experiment (same affect slot, data, budget, initialization, and seeds;
plain LoRA), affect-only vs.\ five-field e2v TAA rises from $32.71\%$ to
$35.82\%$ ($+3.11$ pp, $95\%$ CI $[0.32,5.86]$, $536$ pairs), showing the
gain exceeds prompt length or generic instruction tuning; the two
non-interchangeable protocols are reported separately.
\begin{table}[t]
\centering
\begingroup
\small
\begin{tabular*}{0.95\columnwidth}{@{\extracolsep{\fill}}lccc@{}}
\toprule
Planner instruction & TAA $\uparrow$ & Macro-F1 $\uparrow$ & TAP $\uparrow$ \\
\midrule
Full five-field          & 0.694 & 0.788 & 0.693 \\
Affect-only              & 0.554 & 0.624 & 0.560 \\
\quad $-$ scene           & 0.636 & 0.689 & 0.629 \\
\quad $-$ pragmatic mode  & 0.593 & 0.682 & 0.588 \\
\quad $-$ prominence      & 0.668 & 0.743 & 0.667 \\
\quad $-$ speech act      & 0.636 & 0.697 & 0.633 \\
\bottomrule
\end{tabular*}
\par
\endgroup
\caption{Contextual-field utility under native, untemplated TT instructions. Full
five-field matches Table~\ref{tab:ablation_cv3}; dropping any field lowers all
three metrics.}
\label{tab:field-ablation}
\end{table}




\paragraph{Planner Ingredients.}
Table~\ref{tab:ablation_lm} evaluates the depth injector and
counterfactual NLL (CF-NLL), separately and jointly, with fixed speaker
condition and in full TT after acoustic realization. Combining both
yields the strongest planner in both regimes, showing component gains
hold across realization settings. Shuffling the five fields
weakens target-label recovery despite preserving content, showing
the planner benefits from structured order over unordered metadata.





\section{Conclusion}

Weak emotion following in token-based TTS arises from two breakpoints in the
editing chain: an emotion label may underspecify context-appropriate delivery,
while a target-aware token plan may lose its intended affect under a
reference-derived acoustic condition. \methodname{} addresses both limitations
by preserving scene, speech act, pragmatic mode, and prominence during
speech-token planning and carrying the same affect target into native acoustic
realization without an auxiliary conditioning branch. Held-out-speaker
experiments across three token-based TTS backbones demonstrate consistent
improvements in automatic and listener-rated target-affect control, while
matched-path analysis reveals complementary yet partially overlapping
contributions from planning and realization. These findings indicate that
reliable emotion editing requires maintaining chain consistency across
specification, planning, and acoustic realization rather than injecting affect
at an isolated synthesis stage.

\bibliography{aaai2027}


\end{document}